\documentclass[aps,prd,reprint,groupedaddress,floatfix,nofootinbib]{revtex4-1}
\usepackage{amsmath,amssymb,bm,graphicx,xcolor,booktabs,tabularx,array,multirow}
\usepackage[colorlinks=true,citecolor=blue,linkcolor=black,urlcolor=blue]{hyperref}
\usepackage{ragged2e}
\usepackage{capt-of}
\usepackage{placeins}
\usepackage{etoolbox}

\newcommand{\posteriorcell}[1]{
  \begin{minipage}[b][0.186\textheight][c]{0.315\textwidth}
  \centering
  \includegraphics[width=\linewidth,height=0.183\textheight,keepaspectratio]{#1.pdf}
  \end{minipage}
}

\newcommand{\eoscell}[1]{
  \begin{minipage}[c][0.205\textheight][c]{0.315\textwidth}
  \centering
  \IfFileExists{#1.pdf}{
    \includegraphics[width=\linewidth,height=0.195\textheight,keepaspectratio]{#1}
  }{\IfFileExists{#1.png}{
    \includegraphics[width=\linewidth,height=0.195\textheight,keepaspectratio]{#1}
  }{\vspace*{0.195\textheight}}}
  \end{minipage}
}
\newcommand{\eoscellcompact}[1]{
  \begin{minipage}[b][0.136\textheight][c]{0.328\textwidth}
  \centering
  \includegraphics[width=\linewidth,height=0.135\textheight,keepaspectratio]{#1.pdf}
  \end{minipage}%
}

\makeatletter
\newenvironment{placedtable}{
  \par\addvspace{\medskipamount}\noindent
  \begin{minipage}{\columnwidth}\def\@captype{table}\centering
}{\end{minipage}\par\addvspace{\medskipamount}}
\makeatother

\begin{document}

\title{Cosmological Neutrino-Mass Constraints across Dark-Energy Parameterizations}
\author{Ping Wang}
\author{Pin Wang}
\author{Jielei Zhang}
\email[Corresponding author: ]{zhangjielei@henu.edu.cn}
\affiliation{School of Physics and Electronics, 
Henan University, Kaifeng 475004, China}

\begin{abstract}
Cosmological constraints on the total neutrino mass depend on the dark-energy model and observational data. This study combines DESI DR2 baryon acoustic oscillation (BAO) and cosmic microwave background (CMB) data with three supernova samples (Pantheon+, Union3, and DES-Dovekie) to constrain seven cosmological models: $\Lambda$CDM, $w$CDM, and five dynamical dark energy models, namely the Chevallier--Polarski--Linder (CPL), Barboza--Alcaniz (BA), exponential (EXP), Jassal--Bagla--Padmanabhan (JBP), and logarithmic (LOG) models. The 95\% upper limits on the total neutrino mass are $0.0683\sim0.0706\,\mathrm{eV}$ for $\Lambda$CDM and $0.0631\sim0.0661\,\mathrm{eV}$ for $w$CDM. Among the five dynamical dark-energy models, JBP gives the tightest limits, while LOG gives the weakest. Parameter degeneracies are further examined, and the analysis is extended by allowing $N_{\rm eff}$ to vary and including cosmic-chronometer (CC) data. Adding CC data generally tightens the neutrino mass limits, while allowing $N_{\rm eff}$ to vary generally weakens them. In an idealized Y5 BAO precision scenario, the upper limit in $\Lambda$CDM decreases from $0.0683$ to $0.0618\,\mathrm{eV}$. The results indicate that neutrino-mass constraints are sensitive to the dark-energy parameterization, the choice of supernova sample, and observational precision.
\end{abstract}

\maketitle

\section{Introduction}
\label{sec:introduction}

In 1998, the Super-Kamiokande experiment found evidence for neutrino oscillations using atmospheric neutrinos~\cite{Fukuda1998}. Solar, reactor, and other neutrino experiments later confirmed this result~\cite{Ahmad2002,KamLAND2003,DayaBay2012}, and global analyses have improved the oscillation parameters~\cite{Esteban2020,deSalas2021}. Neutrino oscillations show that neutrinos have nonzero masses, but they cannot determine the absolute neutrino mass scale. The choice of dark energy model can also affect neutrino mass constraints. For example, an $\alpha$-attractor quintessential inflation model gives $\sum m_\nu<0.067\,\mathrm{eV}$ for a flat universe and $\sum m_\nu<0.116\,\mathrm{eV}$ when spatial curvature is allowed~\cite{Rodrigues2026}. Other studies have found that allowing spatial curvature can alleviate the tension with neutrino oscillation constraints~\cite{Pulido2026}, while certain one-parameter dynamical dark energy models can shift the neutrino mass posterior toward positive values~\cite{Yang2026}. Beta-decay and neutrinoless double-beta-decay experiments provide other ways to study neutrino masses~\cite{KATRIN2025,GERDA2020}. Cosmological observations offer an independent approach. In the early universe, neutrinos were part of the cosmic neutrino background and moved at nearly the speed of light. As the universe expanded and cooled, massive neutrinos became nonrelativistic. Massive neutrinos affect the expansion history of the universe and suppress the growth of matter perturbations on scales below their characteristic free-streaming length~\cite{Hu1998,Lesgourgues2006,LesgourguesPastor2012,Hannestad2010}. This scale-dependent suppression leaves characteristic signatures in the matter power spectrum, while massive neutrinos also affect CMB anisotropies and gravitational lensing~\cite{Wong2011,GerbinoLattanzi2017,Abazajian2016,Dvorkin2019}. Therefore, cosmological observations provide an independent way to constrain the total neutrino mass, $\sum m_\nu$.

Cosmological limits on neutrino masses have become tighter in recent years. Planck CMB observations, including temperature, polarization, and lensing measurements, provide precise constraints on cosmological parameters~\cite{PlanckLikelihood2020,Planck2020,PlanckLensing2020}. Combining Planck CMB and baryon acoustic oscillation (BAO) data gives $\sum m_\nu<0.12\,\mathrm{eV}$ at 95\% confidence in the $\Lambda$CDM model~\cite{Planck2020}. New analyses of Planck PR4 and CMB lensing from ACT have further improved these measurements~\cite{CamSpec2022,ACTMap2024,ACTDR62023,PlanckPR4Lensing2022,NPIPE2020}. BAO measurements from SDSS, eBOSS, and DESI also provide more precise cosmic distances~\cite{Eisenstein2005,EisensteinReconstruction2007,eBOSS2021,DESIDesign2016,DESIDR1Galaxies2025,DESIDR12025,DESIDR2Lya2025,DESIDR22025}. In particular, DESI DR2 BAO combined with Planck and ACT CMB data gives $\sum m_\nu<0.0642\,\mathrm{eV}$ at 95\% credibility for $\Lambda$CDM with three degenerate massive neutrinos~\cite{DESINeutrino2025}. This limit is close to the minimum value expected for the normal mass ordering. However, the corresponding limit becomes about $0.163\,\mathrm{eV}$ in the $w_0w_a$CDM model~\cite{DESINeutrino2025}. Thus, neutrino mass constraints depend on the cosmological model as well as the observations~\cite{Hannestad2005,DiValentino2022,NaredoTuero2024}.

Dark energy is used to explain the accelerated expansion of the universe, first found through Type Ia supernova observations~\cite{Riess1998,Perlmutter1999}. In the standard $\Lambda$CDM model, dark energy is described by a cosmological constant with $w(z)=-1$. Although this model agrees well with many observations, the nature of dark energy remains unknown~\cite{Weinberg1989,SahniStarobinsky2000,PeeblesRatra2003,Copeland2006,Caldwell1998,Frieman2008,Weinberg2013}. Several models therefore allow the dark energy equation of state to change with time, including the CPL, BA, and JBP parameterizations~\cite{HutererTurner2001,Chevallier2001,Linder2003,Barboza2008,Jassal2005,Efstathiou1999,Linder2005,CaldwellLinder2005}. Recent DESI measurements have increased interest in dynamical dark energy. DESI DR2 BAO combined with CMB and Type Ia supernova data shows a preference for evolving dark energy over $\Lambda$CDM at about $2.8\sim4.2\sigma$, depending on the supernova sample~\cite{DESIDR22025,DESIDarkEnergy2025,BansalHuterer2025,Chaudhary2026,Li2026,DESFinal2026}. Pantheon+, Union3, and DES supernova compilations use different samples and methods~\cite{Pantheon2018,PantheonPlus2022,Brout2022,Union32024,DESSN5YR2024}. After the DES five-year sample was recalibrated to form DES-Dovekie, the reported significance for the corresponding data combination decreased from about $4.2\sigma$ to $3.2\sigma$~\cite{DESDovekie2026,Wang2026}. These results show that the evidence for dynamical dark energy still needs further tests. Differences between supernova samples may also affect neutrino mass constraints through their correlations with dark energy parameters.

In this work, we study seven cosmological models: $\Lambda$CDM, $w$CDM, CPL, BA, EXP, JBP, and LOG. We combine DESI DR2 BAO and full CMB likelihoods with three supernova samples: Pantheon+, Union3, and DES-Dovekie. We compare the neutrino mass limits, dark energy evolution, and parameter correlations across different models and datasets. We also examine the separate effects of a free $N_{\rm eff}$ and cosmic chronometer (CC) data, which provide additional constraints on $H(z)$~\cite{JimenezLoeb2002,Moresco2022}.

\section{$\Lambda$CDM and Dynamical Dark Energy Models}
\label{sec:models}
Based on the assumption of a homogeneous and isotropic universe on large scales, we consider a spatially flat FLRW cosmological model containing photons, baryons, cold dark matter, massive neutrinos, and dark energy. According to the Friedmann equation, the normalized Hubble expansion rate can be written as
\begin{equation}
\begin{aligned}
E^2(z)\equiv\frac{H^2(z)}{H_0^2}
={}&(\Omega_b+\Omega_c)(1+z)^3\\
&+\Omega_\gamma(1+z)^4
+\frac{\rho_\nu(z)}{\rho_{{\rm crit},0}}\\
&+\Omega_{\rm DE}f_{\rm DE}(z),
\end{aligned}
\label{eq:expansion}
\end{equation}
where $H(z)$ and $H_0$ are the Hubble expansion rates at redshift $z$ and at the present time, respectively. The parameters $\Omega_b$, $\Omega_c$, $\Omega_\gamma$, and $\Omega_{\rm DE}$ represent the present density fractions of baryons, cold dark matter, photons, and dark energy. Here, $\rho_\nu(z)$ is the neutrino energy density, and $\rho_{{\rm crit},0}$ is the present critical density.

The present massive-neutrino density is approximately given by~\cite{Lesgourgues2006}
\begin{equation}
\Omega_\nu h^2
\simeq \dfrac{\sum m_\nu}{93.14\,\mathrm{eV}},
\label{eq:nu_density}
\end{equation}
where $h=H_0/(100\,\mathrm{km\,s^{-1}\,Mpc^{-1}})$ and $\sum m_\nu$ is the total neutrino mass. In the theoretical calculation, the full redshift dependence of the massive-neutrino energy density is retained.

The properties of dark energy are described by its equation of state, $w(z)=p_{\rm DE}(z)/\rho_{\rm DE}(z)$, where $p_{\rm DE}$ and $\rho_{\rm DE}$ are the dark energy pressure and energy density. From energy conservation, the dark energy density evolves as
\begin{equation}
f_{\rm DE}(z)\equiv
\frac{\rho_{\rm DE}(z)}{\rho_{\rm DE}(0)}
=\exp\left[
3\int_0^z
\frac{1+w(z')}{1+z'}\,\mathrm{d}z'
\right].
\label{eq:de_evolution}
\end{equation}

In the $\Lambda$CDM model, dark energy is described by a cosmological constant with $w(z)=-1$, giving $f_{\rm DE}(z)=1$. The $w$CDM model allows a constant but free equation-of-state parameter $w$, for which $f_{\rm DE}(z)=(1+z)^{3(1+w)}$.

We further consider five dynamical dark energy parameterizations.

\noindent\textbf{(1) CPL.}
The Chevallier--Polarski--Linder
parameterization is~\cite{Chevallier2001,Linder2003}
\begin{equation*}
w_{\rm CPL}(z)
=w_0+w_a\frac{z}{1+z}.
\end{equation*}

\noindent\textbf{(2) BA.}
The Barboza--Alcaniz parameterization
is~\cite{Barboza2008}
\begin{equation*}
w_{\rm BA}(z)
=w_0+w_a\frac{z(1+z)}{1+z^2}.
\end{equation*}

\noindent\textbf{(3) EXP.}
The exponential parameterization is~\cite{Pan2020}
\begin{equation*}
w_{\rm EXP}(z)
=w_0+w_a\left[
\exp\left(\frac{z}{1+z}\right)-1
\right].
\end{equation*}

\noindent\textbf{(4) JBP.}
The Jassal--Bagla--Padmanabhan
parameterization is~\cite{Jassal2005}
\begin{equation*}
w_{\rm JBP}(z)
=w_0+w_a\frac{z}{(1+z)^2}.
\end{equation*}

\noindent\textbf{(5) LOG.}
The logarithmic parameterization is~\cite{Efstathiou1999}
\begin{equation*}
w_{\rm LOG}(z)
=w_0+w_a\ln(1+z).
\end{equation*}

Here, $w_0$ is the present value of the dark energy equation of state, while $w_a$ controls its redshift evolution. All five models satisfy $w(0)=w_0$, but have different redshift dependence. The corresponding dark energy density evolution is calculated using Eq.~\eqref{eq:de_evolution}.

\section{Observational Data and Parameter Estimation}
\label{sec:data_methods}

\subsection{Datasets}
\label{subsec:datasets}
The baseline analysis combines DESI DR2 BAO and full CMB data separately with each of the three Type Ia supernova samples. We consider four types of observational data, including BAO, CMB, SNe, and cosmic chronometers (CC). The CC data are included only in the extended analysis.

\noindent\textbf{(1) DESI DR2 BAO.}
Baryon acoustic oscillations (BAO) provide a standard ruler for measuring cosmic distances and the expansion history of the universe~\cite{SeoEisenstein2003,SeoEisenstein2007}. In this work, we use the BAO measurements from the second data release (DR2) of the Dark Energy Spectroscopic Instrument (DESI)~\cite{DESIDR22025}. The dataset includes bright galaxies (BGS),
luminous red galaxies (LRG), emission-line galaxies (ELG), quasars (QSO), and the Lyman-$\alpha$ forest. The BAO measurements constrain cosmic distances relative to the sound horizon $r_{\mathrm{d}}$ at the baryon drag epoch. The DESI DR2 BAO dataset includes seven effective redshift bins spanning $0.295 \leq z_{\mathrm{eff}} \leq 2.330$. The bright galaxy sample (BGS) at $z_{\mathrm{eff}}=0.295$ provides an isotropic measurement of $D_{\mathrm{V}}/r_{\mathrm{d}}$, while the other six bins provide anisotropic measurements of $D_{\mathrm{M}}/r_{\mathrm{d}}$ and $D_{\mathrm{H}}/r_{\mathrm{d}}$. These include the combined LRG and ELG sample at $z_{\mathrm{eff}}=0.934$. In total, we use 13 BAO distance measurements with their corresponding covariance matrix.

\noindent\textbf{(2) Cosmic Microwave Background (CMB).}
At low multipoles ($\ell<30$), we use the Planck 2018 \texttt{Commander} likelihood for the temperature power spectrum (TT) and the \texttt{SimAll} likelihood for the E-mode polarization power spectrum (EE). These measurements provide information
on large-scale temperature anisotropies and help constrain the optical depth $\tau$ through large-scale polarization. At higher multipoles ($\ell\gtrsim30$), we use the Planck PR4/NPIPE \texttt{CamSpec} likelihood, which includes the TT, TE, and EE power spectra. These data contain information from the acoustic peaks and damping tail, helping to constrain the physical matter densities, the angular acoustic scale, and the primordial power spectrum~\cite{CamSpec2022}. In addition, we include the ACT DR6--Planck baseline CMB-lensing power-spectrum likelihood. The reconstructed lensing signal provides information on the integrated gravitational potentials and the growth of matter structure~\cite{ACTDR62023}.

\noindent\textbf{(3) Type Ia Supernovae.} Pantheon+ contains 1701 light curves from 1550 unique Type Ia supernovae (SNe Ia)~\cite{PantheonPlus2022}. The Union3 sample includes 2087 SNe Ia collected from several surveys~\cite{Union32024}. The updated DES-Dovekie sample contains 1820 SNe Ia, including 1623 from the five-year Dark Energy Survey and 197 from low-redshift
surveys~\cite{DESDovekie2026}. Each dataset provides redshift and luminosity distance information and uses its own covariance matrix or likelihood method. In this work, we combine each supernova dataset separately with the same BAO+CMB data, rather than combining the supernova samples directly because some of them overlap.

\noindent\textbf{(4) Cosmic Chronometers (CC).}
We use 42 observational Hubble parameter data  points obtained from the cosmic chronometer (CC) method. This method uses the age differences of passively evolving galaxies to measure the Hubble parameter $H(z)$ at different redshifts~\cite{JimenezLoeb2002,Stern2010,Moresco2012,Moresco2016}. In the likelihood analysis, we include the systematic covariance of 15 data points following Moresco~\cite{Moresco2020}. This covariance includes uncertainties from stellar population models and the initial mass function. For the other 27 data points, we set the unavailable cross-covariances to zero. We use a split-normal distribution to handle asymmetric errors. The data from Borghi (2022) and Jiao (2023) share some galaxy samples and may be correlated~\cite{Borghi2022,Jiao2023}. Since their cross-covariance is not available, we ignore this correlation in our analysis.

\subsection{Methodology}
\label{subsec:Methodology}

In this work, we use Cobaya for Markov Chain Monte Carlo (MCMC) sampling, CAMB to calculate theoretical cosmological observables, and GetDist to analyze the posterior distributions of cosmological parameters~\cite{Cobaya2020,CAMB2000,GetDist2019}. We use the PPF method to treat dark energy perturbations and the Mead2016 model for nonlinear corrections~\cite{FangHuLewis2008,Mead2016}. For each model and data combination, we run four MCMC chains and set the convergence criterion to $R-1<0.01$. The common set of free cosmological parameters is given by
\begin{equation}
\begin{split}
\boldsymbol{\theta}_{\rm base}=\{&
\Omega_bh^2,\Omega_ch^2,100\theta_{\rm MC},\tau,\\
&\ln(10^{10}A_s),n_s,\sum m_\nu\}.
\end{split}
\label{eq:parameters}
\end{equation}

The $w$CDM model includes a free parameter $w$, while the dynamical dark energy models include $w_0$ and $w_a$. We assume a spatially flat universe with three degenerate massive neutrinos and adopt $\sum m_\nu\in[0,5]\,\mathrm{eV}$. The baseline analysis combines DESI DR2 BAO and CMB data separately with three supernova samples, fixing $N_{\rm eff}=3.044$. We consider two independent extensions: allowing $N_{\rm eff}$ to vary or adding 42 CC measurements while keeping $N_{\rm eff}=3.044$. The cosmological parameters and their uniform prior ranges for different models are listed in Table~\ref{tab:priors}.

\begin{placedtable}
\caption{Cosmological parameters and priors used for different models in this work. All priors are flat within the given ranges. The common parameters, including $\sum m_\nu$, are used in all seven models.}
\label{tab:priors}
\footnotesize
\setlength{\tabcolsep}{3pt}
\renewcommand{\arraystretch}{1.42}
\begin{tabular*}{\columnwidth}{@{\extracolsep{\fill}}lcr@{}}
\hline
\hline
Model & Parameter & Prior \\
\hline
\textbf{$\boldsymbol{\Lambda}$CDM$+\sum m_\nu$}
 & $\Omega_bh^2$ & $\mathcal{U}[0.005,0.100]$ \\
 & $\Omega_ch^2$ & $\mathcal{U}[0.001,0.990]$ \\
 & $100\theta_{\rm MC}$ & $\mathcal{U}[0.5,10]$ \\
 & $\tau$ & $\mathcal{U}[0.01,0.80]$ \\
 & $\ln(10^{10}A_s)$ & $\mathcal{U}[1.61,3.91]$ \\
 & $n_s$ & $\mathcal{U}[0.80,1.20]$ \\
 & $\sum m_\nu\,(\mathrm{eV})$ & $\mathcal{U}[0,5]$ \\
\addlinespace[2pt]
\textbf{$w$CDM$+\sum m_\nu$}
 & $w$ & $\mathcal{U}[-3,1]$ \\
\addlinespace[2pt]
\textbf{Dynamical DE $+\sum m_\nu$}
 & $w_0$ & $\mathcal{U}[-3,1]$ \\
 & $w_a$ & $\mathcal{U}[-6,3]$ \\
\addlinespace[2pt]
\textbf{Extension}
 & $N_{\rm eff}$ & $\mathcal{U}[0.05,10]$ \\
\hline
\hline
\end{tabular*}
\end{placedtable}

To investigate the impact of improved BAO measurement precision on neutrino mass constraints, we consider another illustrative scenario within the $\Lambda$CDM model. We use the original 13 DESI DR2 BAO measurements and their covariance matrix as the Y3 reference scenario, corresponding to the first three years of DESI observations~\cite{DESIDR22025}. In BAO forecasting, the statistical covariance approximately scales inversely with the effective survey volume~\cite{SeoEisenstein2007}. Assuming that the effective survey volume increases in proportion to the observing duration, an extension from three to five years gives an approximate covariance scaling factor of $3/5$. We therefore define the Y5 scenario by adopting $C_{\rm Y5}=(3/5)C_{\rm DR2}$, while keeping the BAO central values and effective redshifts unchanged. This corresponds to a reduction of approximately 22.5\% in the measurement uncertainties, with the correlation coefficients preserved. We also keep the CMB and SNe data, cosmological parameter priors, and theoretical settings unchanged. The Y5 scenario is a simplified precision-scaling test rather than an official DESI five-year forecast.

\section{Results}
\label{sec:results}

In this section, we present the parameter constraints for seven cosmological models. We combine DESI DR2 BAO and CMB data separately with Pantheon+, Union3, and DES-Dovekie to compare the results across different models and data combinations.

Table~\ref{tab:baseline_parameters} shows that neutrino mass constraints do not necessarily become weaker when more dark energy parameters are introduced. Although $w$CDM has one more free parameter than $\Lambda$CDM, it gives slightly tighter 95\% upper limits on $\sum m_\nu$ for all three supernova samples. When the dark energy equation of state is allowed to evolve with redshift, the neutrino mass upper limits generally increase. However, the five dynamical dark energy models give different constraints despite having the same number of dark energy parameters. Among them, JBP gives the tightest limits, ranging from $0.0883$ to $0.0972\,\mathrm{eV}$, while LOG gives the weakest limits, ranging from $0.1265$ to $0.1521\,\mathrm{eV}$. This suggests that neutrino mass constraints depend not only on the number of free parameters but also on the form of dark energy evolution. The differences between supernova samples are also more pronounced in the dynamical dark energy models. For example, in CPL, Union3 gives an upper limit of $0.1398\,\mathrm{eV}$, about 21\% higher than the $0.1159\,\mathrm{eV}$ obtained with Pantheon+. In contrast, the differences among the three supernova samples are much smaller in $\Lambda$CDM and $w$CDM. Similar differences can be seen in the constraints on other cosmological parameters.

\onecolumngrid
\begin{placedtable}
\renewcommand{\arraystretch}{1.25}
\centering
\caption{Cosmological parameter constraints for the baseline analysis with DESI DR2 BAO, full CMB, and each supernova compilation. The total neutrino mass is reported as a one-sided 95\% upper limit, other parameters are medians with central 68\% credible intervals.}
\label{tab:baseline_parameters}
\small
\setlength{\tabcolsep}{5pt}
\resizebox{\textwidth}{!}{%
\begin{tabular}{@{}lccccc@{}}
\hline
\hline
Model/Dataset & $\Omega_{\rm m}$ & $H_0$ (km s$^{-1}$ Mpc$^{-1}$) & $w$ or $w_0$ & $w_a$ & $\sum m_\nu$ (eV) \\
\hline
\multicolumn{6}{@{}l}{\textbf{$\boldsymbol{\Lambda}\mathbf{CDM}+\boldsymbol{\sum m_\nu}$}} \\
BAO + CMB + Pantheon+ & $0.3021\pm0.0036$ & $68.27\pm0.29$ & -- & -- & $<0.0683$ \\
BAO + CMB + Union3 & $0.3019\pm0.0037$ & $68.29\pm0.29$ & -- & -- & $<0.0685$ \\
BAO + CMB + DES-Dovekie & $0.3024\pm0.0036$ & $68.25\pm0.29$ & -- & -- & $<0.0706$ \\
\multicolumn{6}{@{}l}{\textbf{$\boldsymbol{w}\mathbf{CDM}+\boldsymbol{\sum m_\nu}$}} \\
BAO + CMB + Pantheon+ & $0.3044\pm0.0051$ & $67.94\pm0.57$ & $-0.985\pm0.023$ & -- & $<0.0661$ \\
BAO + CMB + Union3 & $0.3045\pm0.0060$ & $67.94\pm0.69$ & $-0.985\pm0.027$ & -- & $<0.0650$ \\
BAO + CMB + DES-Dovekie & $0.3057\pm0.0048$ & $67.80\pm0.53$ & $-0.979\pm0.021$ & -- & $<0.0631$ \\
\multicolumn{6}{@{}l}{\textbf{$\mathbf{CPL}+\boldsymbol{\sum m_\nu}$}} \\
BAO + CMB + Pantheon+ & $0.3108\pm0.0058$ & $67.53\pm0.61$ & $-0.847\pm0.056$ & $-0.556\pm0.213$ & $<0.1159$ \\
BAO + CMB + Union3 & $0.3266\pm0.0089$ & $65.96\pm0.85$ & $-0.678\pm0.093$ & $-1.029\pm0.322$ & $<0.1398$ \\
BAO + CMB + DES-Dovekie & $0.3130\pm0.0055$ & $67.35\pm0.55$ & $-0.813\pm0.056$ & $-0.682\pm0.231$ & $<0.1269$ \\
\multicolumn{6}{@{}l}{\textbf{$\mathbf{BA}+\boldsymbol{\sum m_\nu}$}} \\
BAO + CMB + Pantheon+ & $0.3105\pm0.0058$ & $67.57\pm0.60$ & $-0.867\pm0.048$ & $-0.276\pm0.106$ & $<0.1159$ \\
BAO + CMB + Union3 & $0.3254\pm0.0089$ & $66.08\pm0.85$ & $-0.727\pm0.079$ & $-0.491\pm0.151$ & $<0.1345$ \\
BAO + CMB + DES-Dovekie & $0.3124\pm0.0056$ & $67.42\pm0.56$ & $-0.843\pm0.049$ & $-0.328\pm0.114$ & $<0.1252$ \\
\multicolumn{6}{@{}l}{\textbf{$\mathbf{EXP}+\boldsymbol{\sum m_\nu}$}} \\
BAO + CMB + Pantheon+ & $0.3111\pm0.0059$ & $67.53\pm0.61$ & $-0.856\pm0.051$ & $-0.433\pm0.165$ & $<0.1229$ \\
BAO + CMB + Union3 & $0.3263\pm0.0088$ & $66.03\pm0.84$ & $-0.707\pm0.083$ & $-0.769\pm0.242$ & $<0.1476$ \\
BAO + CMB + DES-Dovekie & $0.3128\pm0.0055$ & $67.39\pm0.54$ & $-0.830\pm0.051$ & $-0.510\pm0.176$ & $<0.1336$ \\
\multicolumn{6}{@{}l}{\textbf{$\mathbf{JBP}+\boldsymbol{\sum m_\nu}$}} \\
BAO + CMB + Pantheon+ & $0.3092\pm0.0057$ & $67.60\pm0.60$ & $-0.820\pm0.080$ & $-1.037\pm0.477$ & $<0.0883$ \\
BAO + CMB + Union3 & $0.3269\pm0.0100$ & $65.78\pm0.97$ & $-0.551\pm0.143$ & $-2.346\pm0.764$ & $<0.0964$ \\
BAO + CMB + DES-Dovekie & $0.3128\pm0.0056$ & $67.24\pm0.57$ & $-0.744\pm0.085$ & $-1.454\pm0.516$ & $<0.0972$ \\
\multicolumn{6}{@{}l}{\textbf{$\mathbf{LOG}+\boldsymbol{\sum m_\nu}$}} \\
BAO + CMB + Pantheon+ & $0.3111\pm0.0058$ & $67.55\pm0.60$ & $-0.861\pm0.049$ & $-0.399\pm0.155$ & $<0.1265$ \\
BAO + CMB + Union3 & $0.3259\pm0.0087$ & $66.09\pm0.83$ & $-0.719\pm0.080$ & $-0.707\pm0.226$ & $<0.1521$ \\
BAO + CMB + DES-Dovekie & $0.3128\pm0.0055$ & $67.40\pm0.55$ & $-0.836\pm0.051$ & $-0.474\pm0.171$ & $<0.1377$ \\
\hline
\hline
\end{tabular}%
}
\end{placedtable}

\begin{placedtable}
\centering
\caption{Comparison of one-sided 95\% upper limits on the total neutrino mass for the baseline, $+\mathrm{CC}$, and free-$N_{\rm eff}$ analyses. All combinations include DESI DR2 BAO and CMB data together with the supernova sample listed. Parentheses give the median and central 68\% credible interval of $N_{\rm eff}$.}
\label{tab:mnu_compare}
\small
\renewcommand{\arraystretch}{1.23}
\setlength{\tabcolsep}{3.5pt}
\begin{tabular*}{\textwidth}{@{\extracolsep{\fill}}lccc@{}}
\hline
\hline
Model / Dataset & Baseline & $+\mathrm{CC}$ & Free $N_{\rm eff}$ \\
 & $\sum m_\nu$ (eV) & $\sum m_\nu$ (eV) & $\sum m_\nu$ (eV) \quad ($N_{\rm eff}$) \\
\hline
\multicolumn{4}{@{}l}{\textbf{$\boldsymbol{\Lambda}\mathbf{CDM}+\boldsymbol{\sum m_\nu}$}} \\
\addlinespace[1.5pt]
BAO + CMB + Pantheon+ & $< 0.0683$ &$< 0.0674$ &$< 0.0786\; (3.14\pm 0.17)$ \\
BAO + CMB + Union3 & $< 0.0685$ &$< 0.0668$ &$< 0.0778\; (3.14\pm 0.17)$ \\
BAO + CMB + DES-Dovekie & $< 0.0706$ &$< 0.0693$ &$< 0.0801\; (3.12\pm 0.17)$ \\
\addlinespace[5pt]
\multicolumn{4}{@{}l}{\textbf{$\boldsymbol{w}\mathbf{CDM}+\boldsymbol{\sum m_\nu}$}} \\
\addlinespace[1.5pt]
BAO + CMB + Pantheon+ & $< 0.0661$ &$< 0.0647$ &$< 0.0732\; (3.19\pm 0.18)$ \\
BAO + CMB + Union3 & $< 0.0650$ &$< 0.0652$ &$< 0.0709\; (3.19\pm 0.19)$ \\
BAO + CMB + DES-Dovekie & $< 0.0631$ &$< 0.0629$ &$< 0.0711\; (3.20\pm 0.18)$ \\
\addlinespace[5pt]
\multicolumn{4}{@{}l}{\textbf{$\mathbf{CPL}+\boldsymbol{\sum m_\nu}$}} \\
\addlinespace[1.5pt]
BAO + CMB + Pantheon+ & $< 0.1159$ &$< 0.1150$ &$< 0.1194\; (3.04\pm 0.19)$ \\
BAO + CMB + Union3 & $< 0.1398$ &$< 0.1348$ &$< 0.1392\; (3.00\pm 0.19)$ \\
BAO + CMB + DES-Dovekie & $< 0.1269$ &$< 0.1242$ &$< 0.1289\; (3.02\pm 0.19)$ \\
\addlinespace[5pt]
\multicolumn{4}{@{}l}{\textbf{$\mathbf{BA}+\boldsymbol{\sum m_\nu}$}} \\
\addlinespace[1.5pt]
BAO + CMB + Pantheon+ & $< 0.1159$ &$< 0.1147$ &$< 0.1185\; (3.03\pm 0.18)$ \\
BAO + CMB + Union3 & $< 0.1345$ &$< 0.1322$ &$< 0.1400\; (3.00\pm 0.19)$ \\
BAO + CMB + DES-Dovekie & $< 0.1252$ &$< 0.1219$ &$< 0.1281\; (3.02\pm 0.18)$ \\
\addlinespace[5pt]
\multicolumn{4}{@{}l}{\textbf{$\mathbf{EXP}+\boldsymbol{\sum m_\nu}$}} \\
\addlinespace[1.5pt]
BAO + CMB + Pantheon+ & $< 0.1229$ &$< 0.1222$ &$< 0.1254\; (3.03\pm 0.18)$ \\
BAO + CMB + Union3 & $< 0.1476$ &$< 0.1413$ &$< 0.1484\; (2.99\pm 0.18)$ \\
BAO + CMB + DES-Dovekie & $< 0.1336$ &$< 0.1308$ &$< 0.1334\; (3.01\pm 0.19)$ \\
\addlinespace[5pt]
\multicolumn{4}{@{}l}{\textbf{$\mathbf{JBP}+\boldsymbol{\sum m_\nu}$}} \\
\addlinespace[1.5pt]
BAO + CMB + Pantheon+ & $< 0.0883$ &$< 0.0882$ &$< 0.0931\; (3.10\pm 0.18)$ \\
BAO + CMB + Union3 & $< 0.0964$ &$< 0.0941$ &$< 0.0998\; (3.07\pm 0.18)$ \\
BAO + CMB + DES-Dovekie & $< 0.0972$ &$< 0.0944$ &$< 0.1027\; (3.07\pm 0.18)$ \\
\addlinespace[5pt]
\multicolumn{4}{@{}l}{\textbf{$\mathbf{LOG}+\boldsymbol{\sum m_\nu}$}} \\
\addlinespace[1.5pt]
BAO + CMB + Pantheon+ & $< 0.1265$ &$< 0.1227$ &$< 0.1302\; (3.02\pm 0.18)$ \\
BAO + CMB + Union3 & $< 0.1521$ &$< 0.1450$ &$< 0.1563\; (2.99\pm 0.18)$ \\
BAO + CMB + DES-Dovekie & $< 0.1377$ &$< 0.1346$ &$< 0.1395\; (3.01\pm 0.19)$ \\
\hline
\hline
\end{tabular*}
\end{placedtable}
\twocolumngrid

In $w$CDM, all three supernova samples give values of $w$ close to $-1$, consistent with a cosmological constant. In the dynamical dark energy models, the constraints on $w_0$ and $w_a$ show larger variations between the supernova samples. Pantheon+ and DES-Dovekie give relatively similar results in some models, whereas Union3 generally favors higher $\Omega_{\rm m}$ and lower $H_0$. These parameter differences may also be related to the variations in the neutrino mass upper limits obtained from different supernova samples.

\begin{figure*}[!t]
\noindent\begin{minipage}[b]{\textwidth}
\centering
\includegraphics[width=0.315\textwidth]{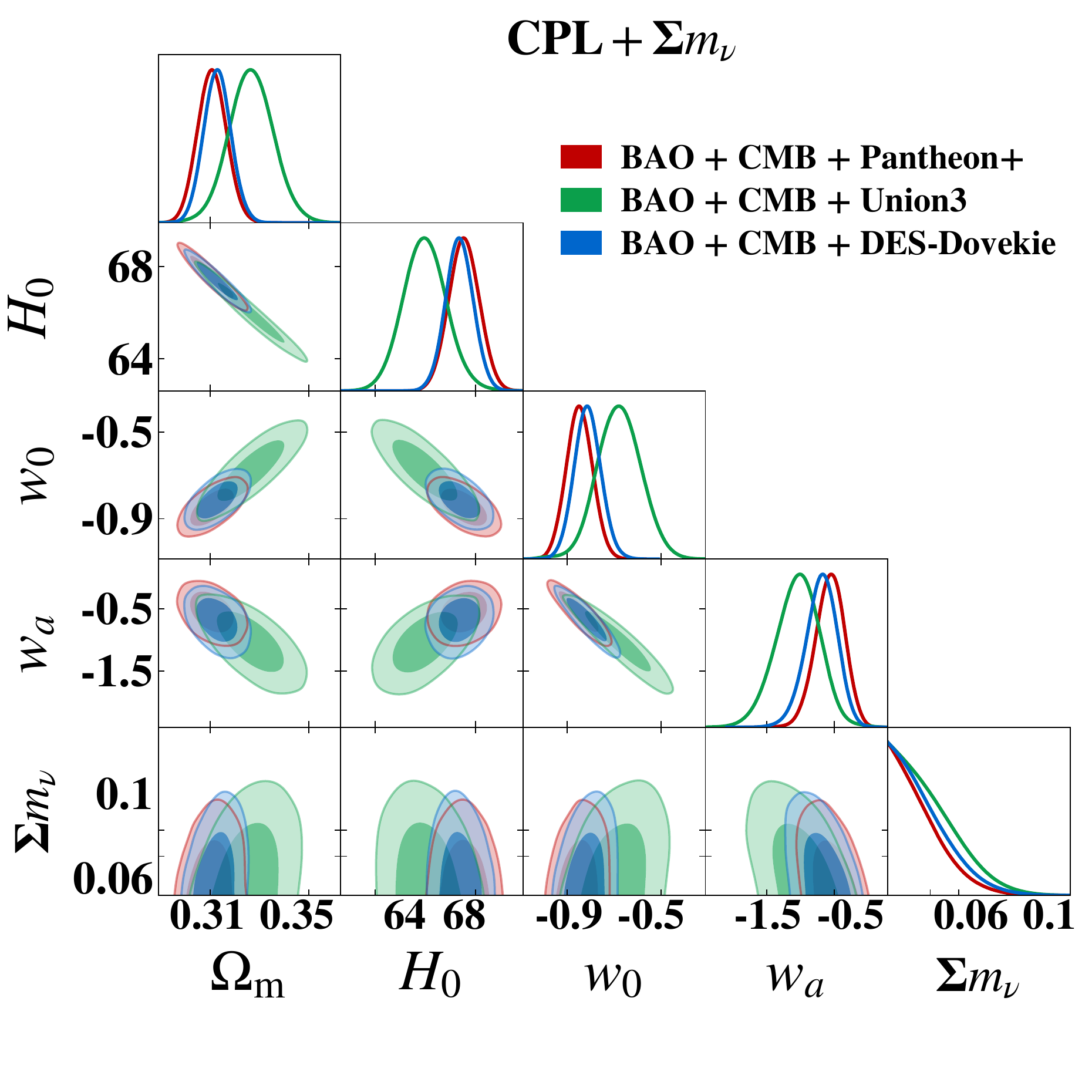}\hfill
\includegraphics[width=0.315\textwidth]{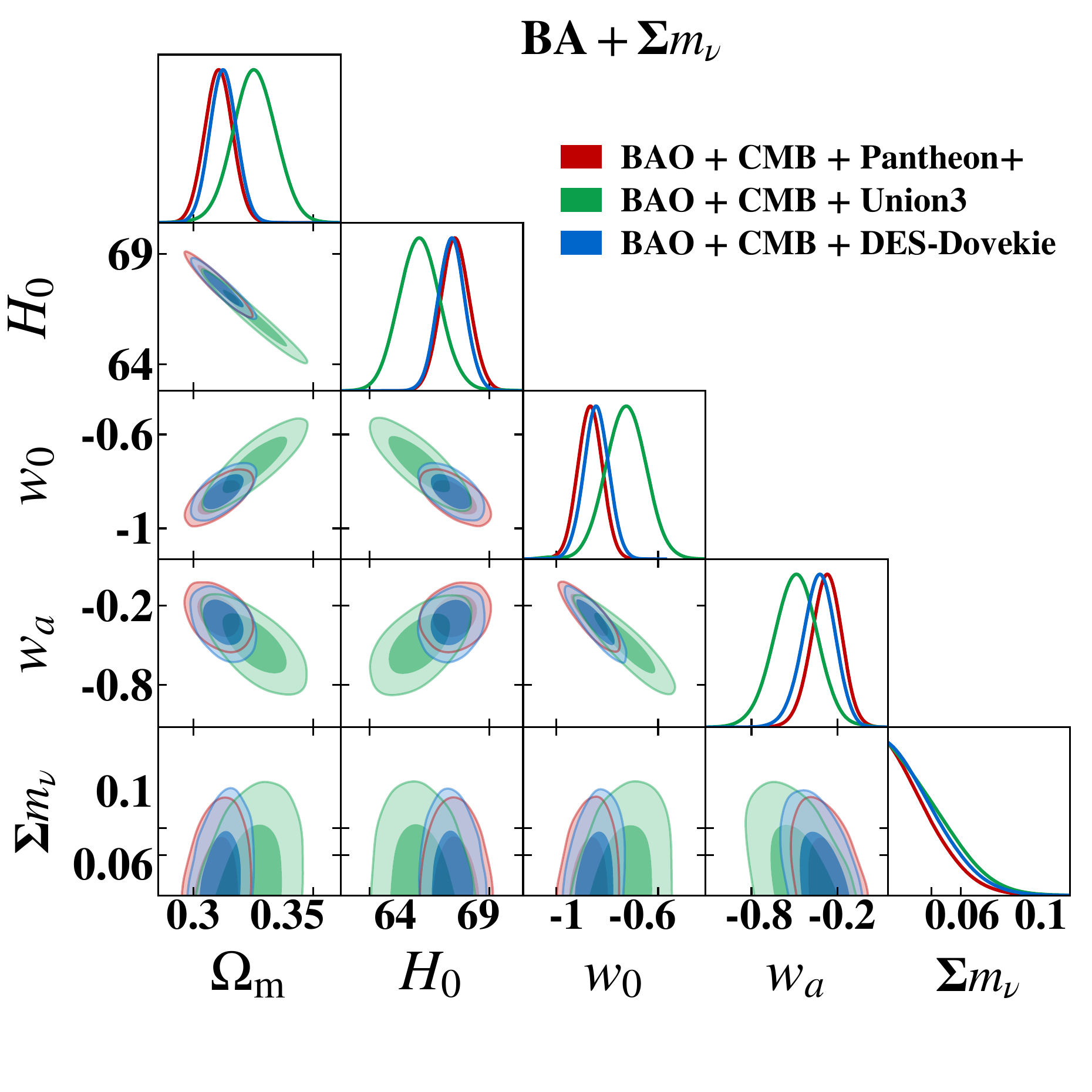}\hfill
\includegraphics[width=0.315\textwidth]{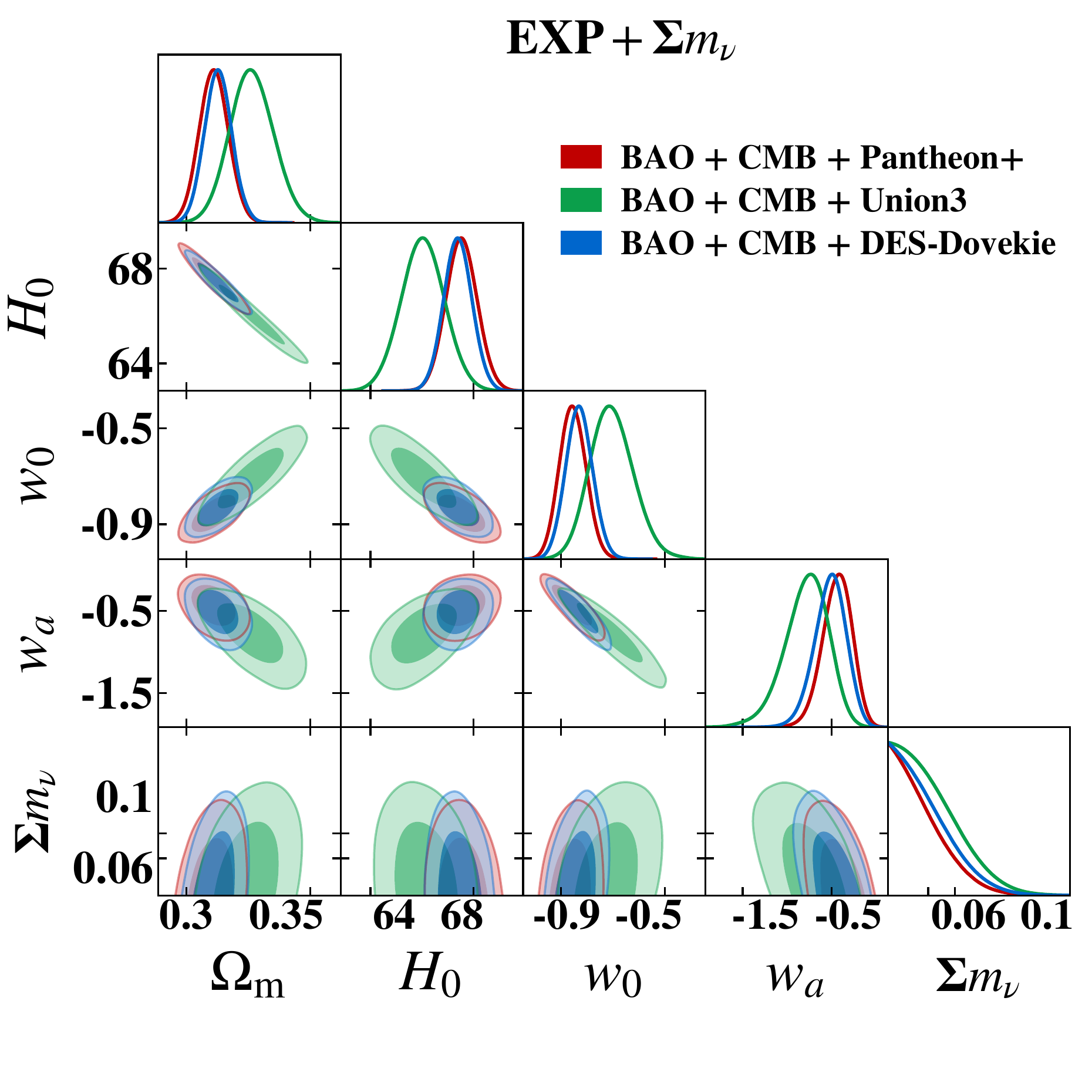}
\par\vspace{5pt}
\includegraphics[width=0.315\textwidth]{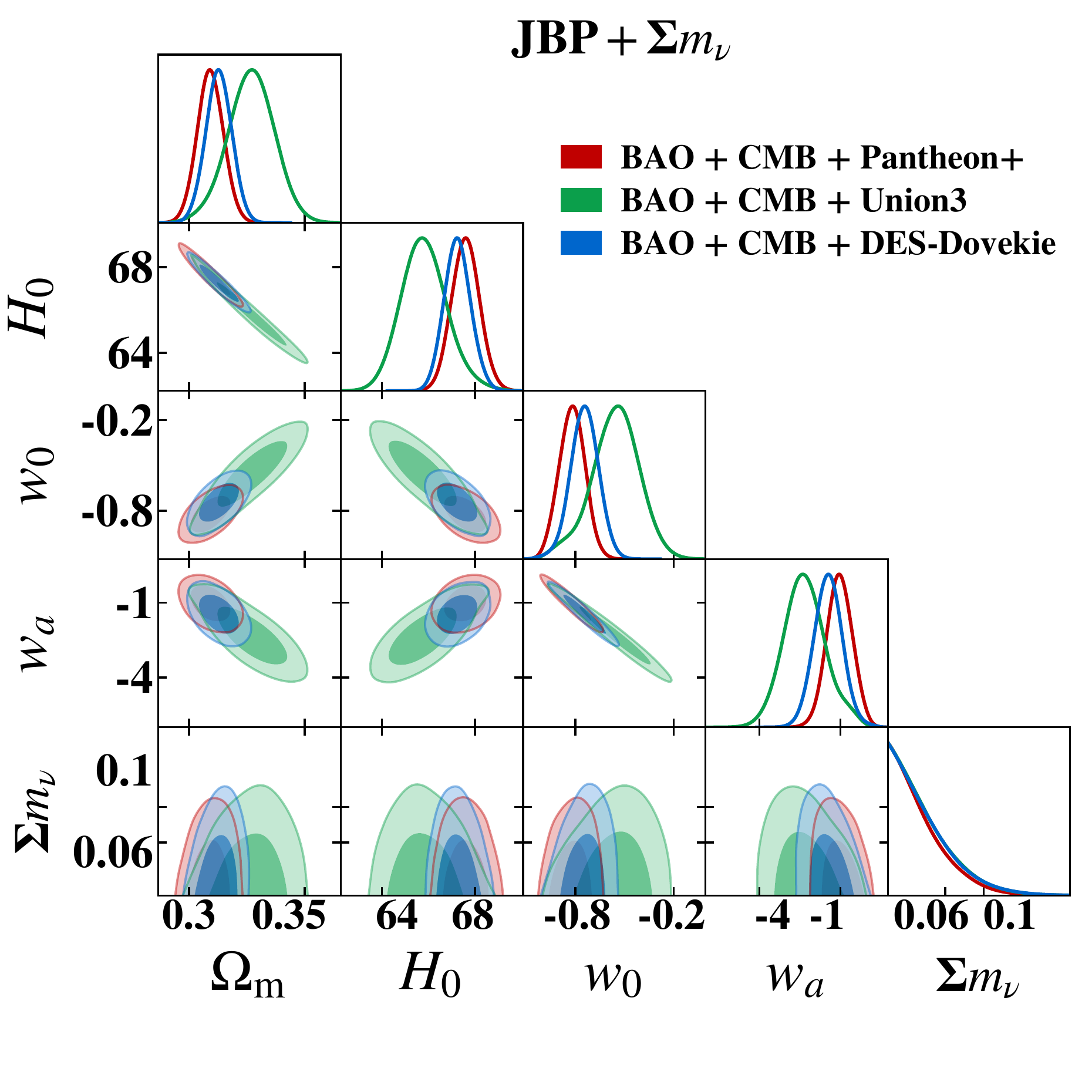}\hspace{0.02\textwidth}
\includegraphics[width=0.315\textwidth]{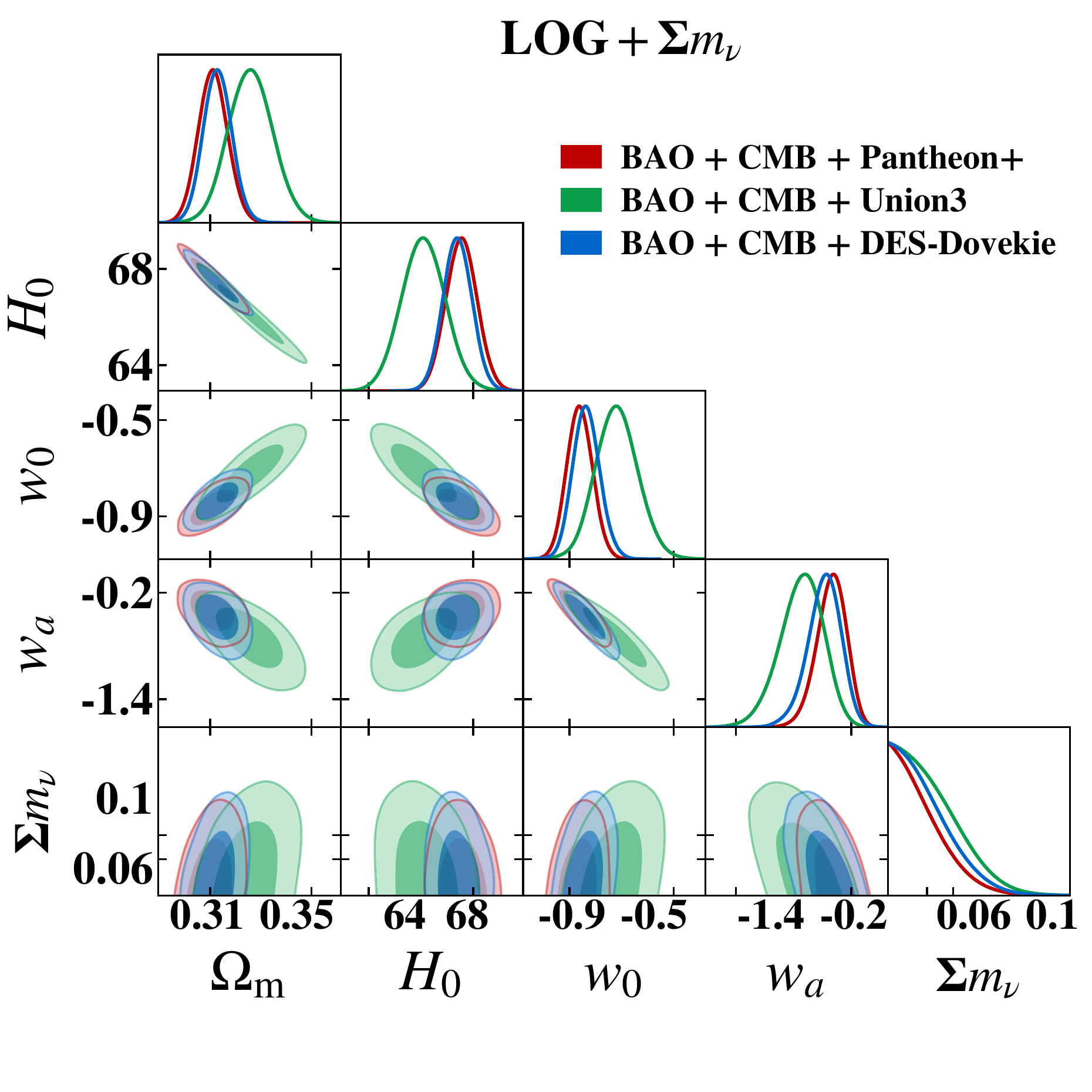}
\captionof{figure}{Joint marginalized posterior distributions for the five dynamical dark energy models, using DESI DR2 BAO and CMB data combined separately with the three supernova samples.}
\label{fig:joint_posteriors}
\end{minipage}\par
\end{figure*}

Figure~\ref{fig:joint_posteriors} shows the joint posterior distributions for the five dynamical dark energy models. A clear anticorrelation is seen between $\Omega_{\rm m}$ and $H_0$, while the elongated $w_0$--$w_a$ contours indicate parameter degeneracies. The positions and shapes of these contours vary with both the supernova sample and the dark energy parameterization. Since the models have different redshift dependences, the allowed ranges of $w_a$ cannot be directly compared across models. The joint posteriors involving $\sum m_\nu$ also show correlations with other cosmological parameters, although these are generally weaker. The differences in these correlations across models and supernova samples help explain the variations in the marginalized neutrino mass upper limits reported in Table~\ref{tab:baseline_parameters}.

To examine how other factors affect the neutrino mass constraints, we consider two independent extensions of the baseline analysis. First, we add 42 cosmic chronometer (CC) measurements while keeping $N_{\rm eff}=3.044$ fixed. Second, we retain the baseline data combinations but allow $N_{\rm eff}$ to vary. Table~\ref{tab:mnu_compare} compares the neutrino mass upper limits from the baseline and extended analyses and also gives the constraints on $N_{\rm eff}$ when it is treated as a free parameter.

Adding the 42 CC measurements generally lowers the neutrino mass upper limits. The changes are small across the models, with reductions of less than 5\%. Only $w$CDM with Union3 shows a slight increase, from $0.0650$ to $0.0652\,\mathrm{eV}$. Among the five dynamical dark energy models, JBP still gives the tightest limits, while LOG gives the weakest. Thus, adding CC data generally tightens the neutrino mass constraints, although the improvement is limited. Allowing $N_{\rm eff}$ to vary increases the neutrino mass upper limits in 19 of the 21 model and data combinations. The largest changes occur in $\Lambda$CDM and $w$CDM. For Pantheon+, the upper limit increases from $0.0683$ to $0.0786\,\mathrm{eV}$ in $\Lambda$CDM and from $0.0661$ to $0.0732\,\mathrm{eV}$ in $w$CDM. The changes are much smaller in the five dynamical dark energy models. Only CPL with Union3 and EXP with DES-Dovekie show slight decreases. The median values of $N_{\rm eff}$ range from $2.99$ to $3.20$, with 68\% uncertainties of approximately $0.17\sim0.19$. These values are consistent with the standard value of $3.044$~\cite{Bennett2021}. Thus, allowing $N_{\rm eff}$ to vary generally weakens the neutrino mass constraints. However, the data show no clear evidence for a departure from the standard value.

\begin{figure*}[!t]
\centering
\begingroup
\newcommand{\mnuLeg}[2]{\textcolor[HTML]{#1}{\rule[0.5ex]{1.70em}{1.7pt}}\,\mbox{#2}}
\small
\makebox[\textwidth][c]{%
  \mnuLeg{111111}{$\Lambda$CDM}\hspace{0.8em}%
  \mnuLeg{0072B2}{$w$CDM}\hspace{0.8em}%
  \mnuLeg{E69F00}{CPL}\hspace{0.8em}%
  \mnuLeg{009E73}{BA}\hspace{0.8em}%
  \mnuLeg{CC79A7}{EXP}\hspace{0.8em}%
  \mnuLeg{D55E00}{JBP}\hspace{0.8em}%
  \mnuLeg{6F3BA5}{LOG}%
}\par
\endgroup
\posteriorcell{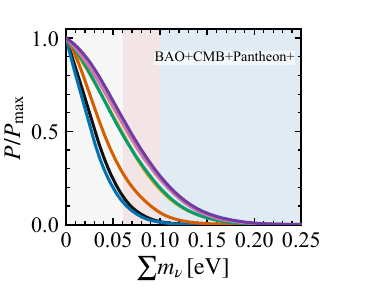}\hfill
\posteriorcell{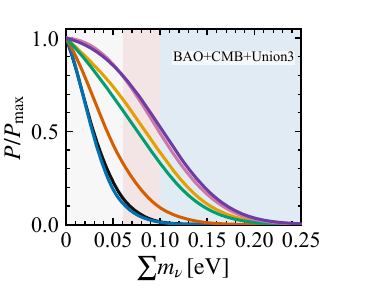}\hfill
\posteriorcell{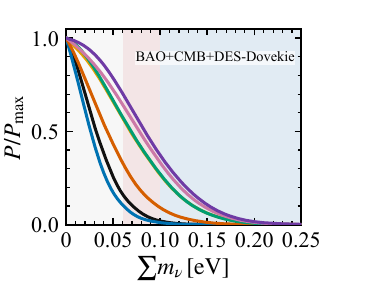}
\par\vspace{-2pt}
\posteriorcell{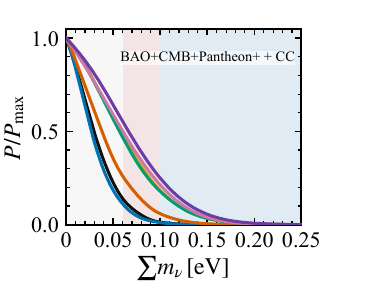}\hfill
\posteriorcell{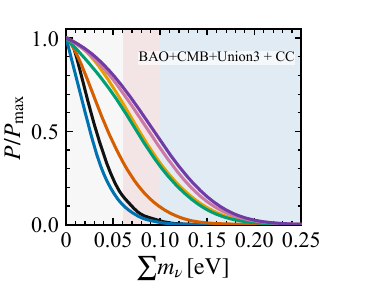}\hfill
\posteriorcell{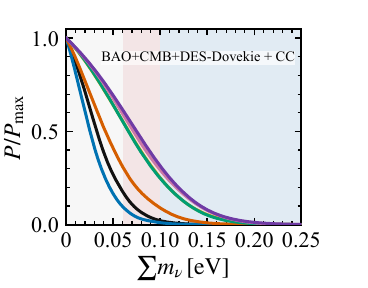}
\par\vspace{-2pt}
\posteriorcell{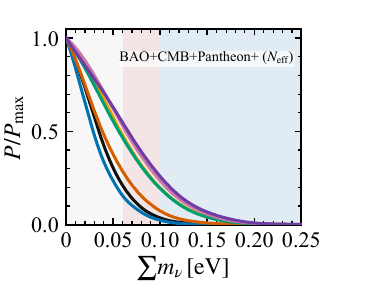}\hfill
\posteriorcell{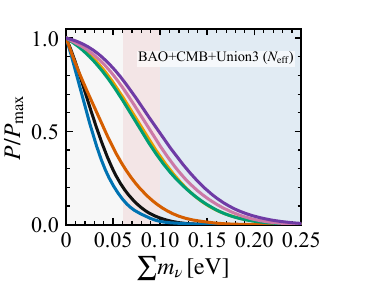}\hfill
\posteriorcell{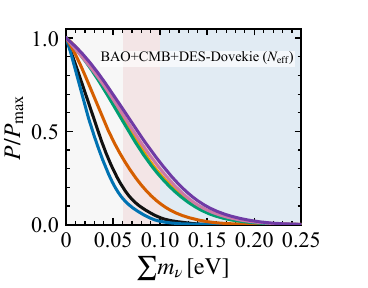}
\caption{One-dimensional marginalized posterior distributions of $\sum m_\nu$ for seven cosmological models, using DESI DR2 BAO and CMB data together with Pantheon+, Union3, and DES-Dovekie. The upper, middle, and lower rows show the baseline, $+\mathrm{CC}$, and free-$N_{\rm eff}$ analyses, respectively. The pink shading covers approximately $0.06\sim0.10\,\mathrm{eV}$ and the blue shading marks masses above $0.10\,\mathrm{eV}$, they are mass-ordering reference regions and not posterior credible intervals.}
\label{fig:baseline_posteriors}
\label{fig:mnu_1d_3x3}
\end{figure*}
Figure~\ref{fig:baseline_posteriors} shows the one-dimensional marginalized posterior distributions of $\sum m_\nu$ for different cosmological models and data combinations. Within the adopted prior range of $0\leq\sum m_\nu\leq5\,\mathrm{eV}$, the posterior probabilities are highest at zero mass and decrease as the mass increases. The main differences between models appear in the high-mass tails. The posterior probabilities decrease more rapidly in $\Lambda$CDM and $w$CDM, while the dynamical dark energy models have longer tails, especially with Union3. The values $0.06$ and $0.10\,\mathrm{eV}$ mark the approximate minimum mass sums for normal and inverted ordering, respectively. However, even if the posterior favors a certain mass range, this alone does not establish which mass ordering is preferred~\cite{HannestadSchwetz2016,NaredoTuero2024,DESINeutrino2025}. Our prior also excludes negative masses, so we cannot determine whether higher posterior probabilities would occur at negative values. To examine the high-mass region, we calculate the posterior probability of $\sum m_\nu\geq0.10\,\mathrm{eV}$ and convert it into a one-sided Gaussian-equivalent significance. The values are $2.366\sim2.504\,\sigma$ for $\Lambda$CDM, $2.514\sim2.580\,\sigma$ for $w$CDM, and $0.783\sim1.906\,\sigma$ for the five dynamical dark energy models. Adding CC data generally increases the one-sided Gaussian-equivalent significance, while allowing $N_{\rm eff}$ to vary generally decreases it. For example, in $\Lambda$CDM with Pantheon+, the significance decreases from $2.504\,\sigma$ to $2.115\,\sigma$ when $N_{\rm eff}$ is free. These trends are broadly consistent with the changes in the neutrino mass upper limits.

\begin{figure*}[!t]
\centering
\eoscellcompact{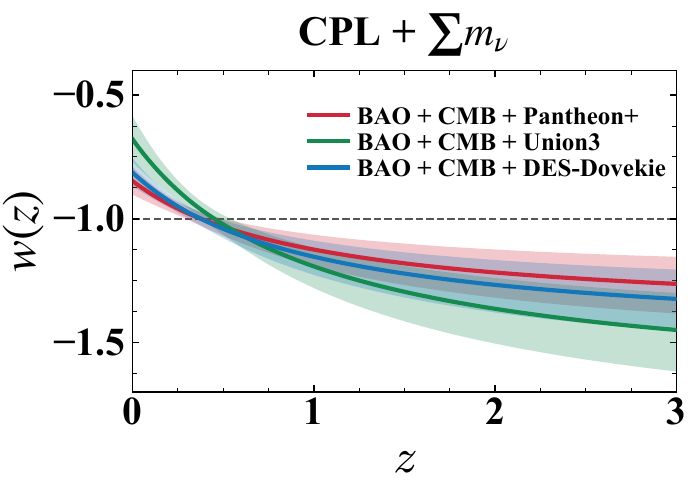}\hfill\eoscellcompact{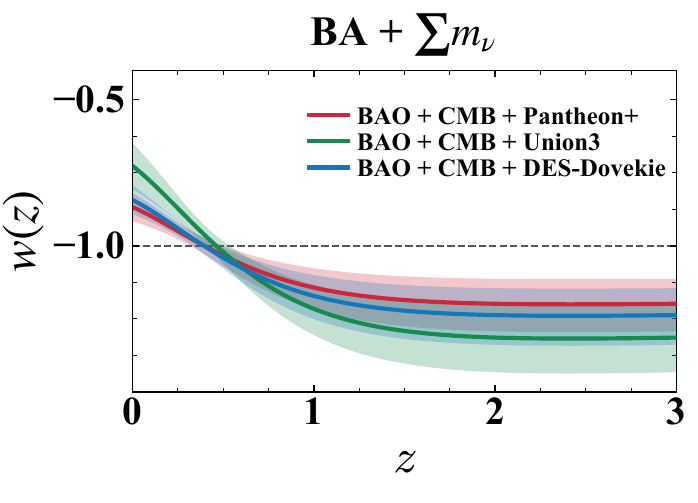}\hfill\eoscellcompact{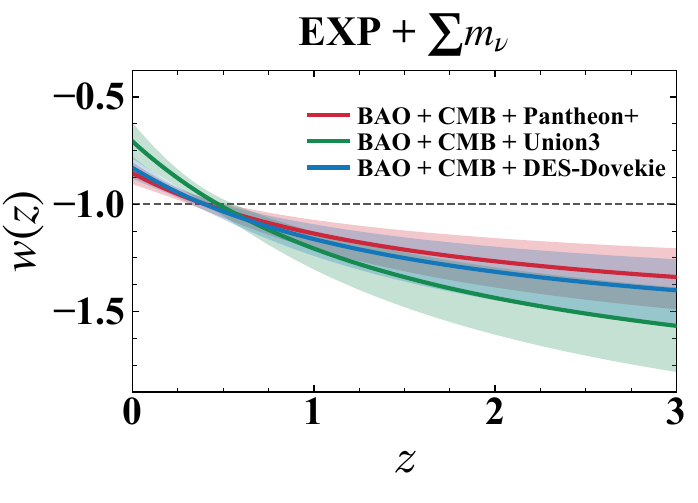}
\par\vspace{0pt}
\makebox[\textwidth][c]{\eoscellcompact{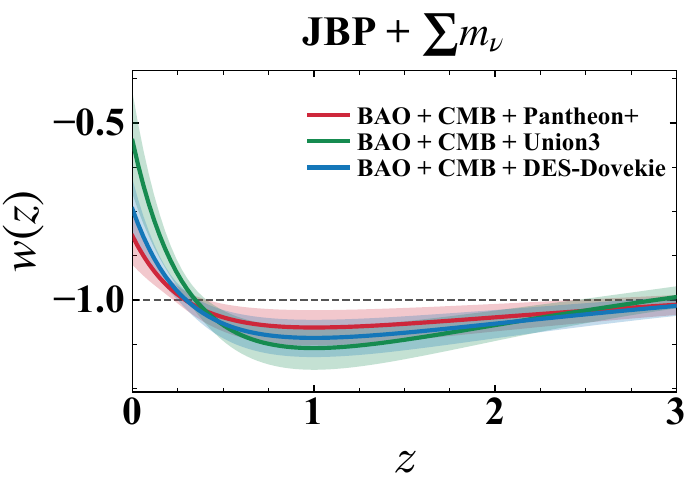}\hspace{0.012\textwidth}\eoscellcompact{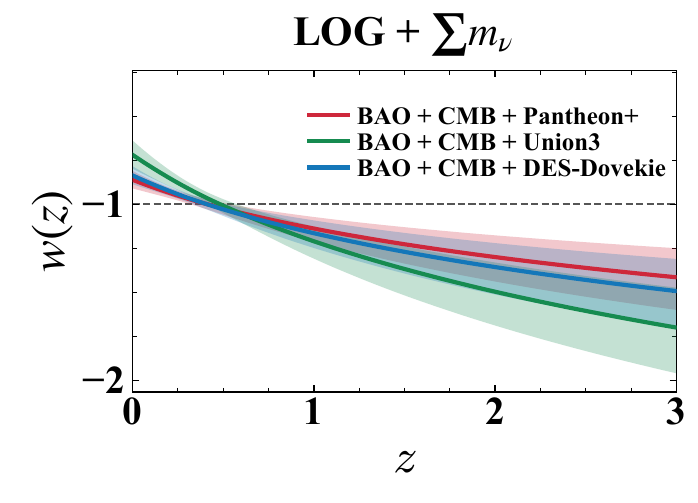}}
\par\vspace{2pt}
\eoscellcompact{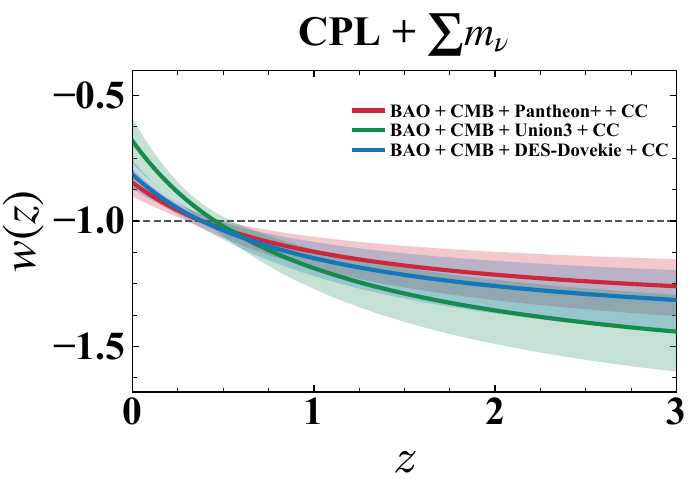}\hfill\eoscellcompact{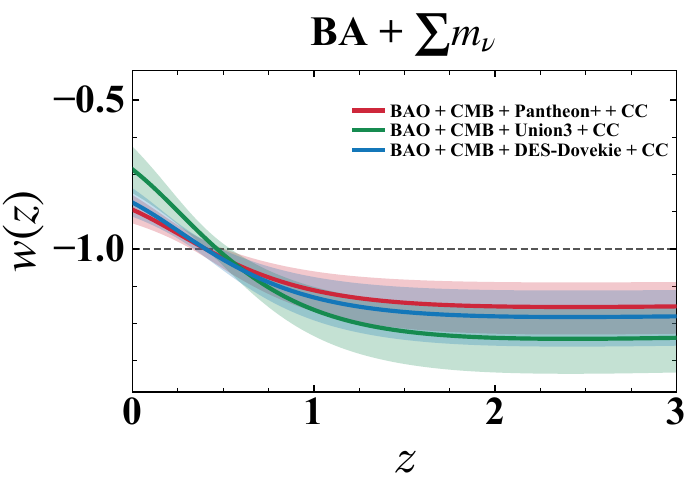}\hfill\eoscellcompact{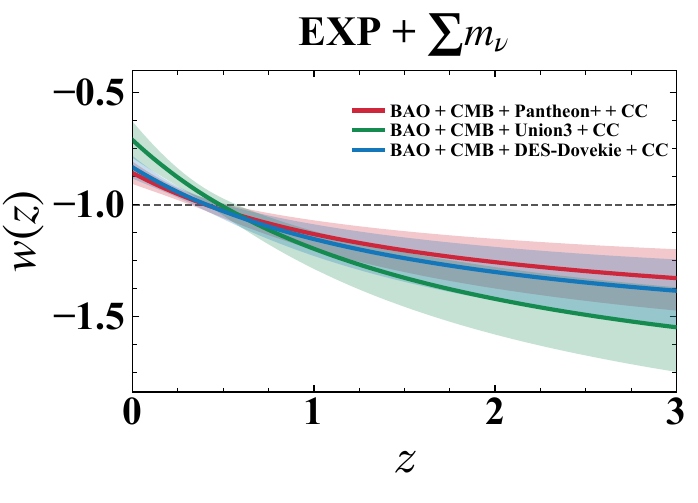}
\par\vspace{0pt}
\makebox[\textwidth][c]{\eoscellcompact{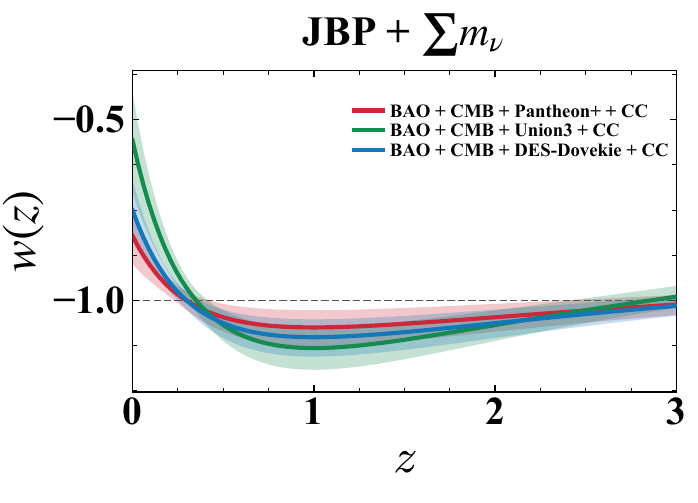}\hspace{0.012\textwidth}\eoscellcompact{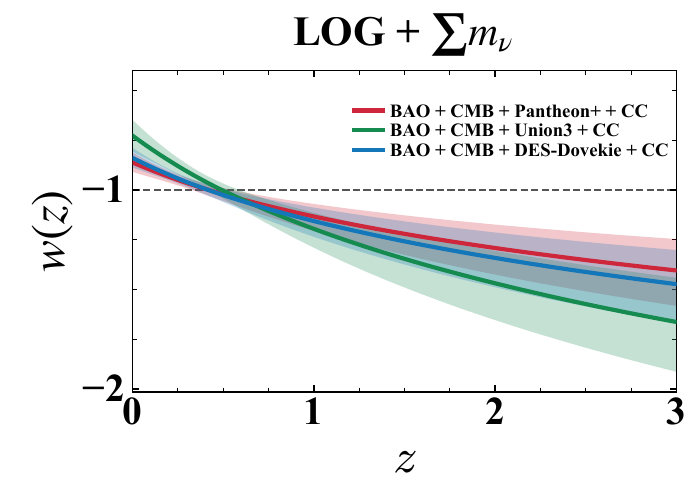}}
\par\vspace{2pt}
\eoscellcompact{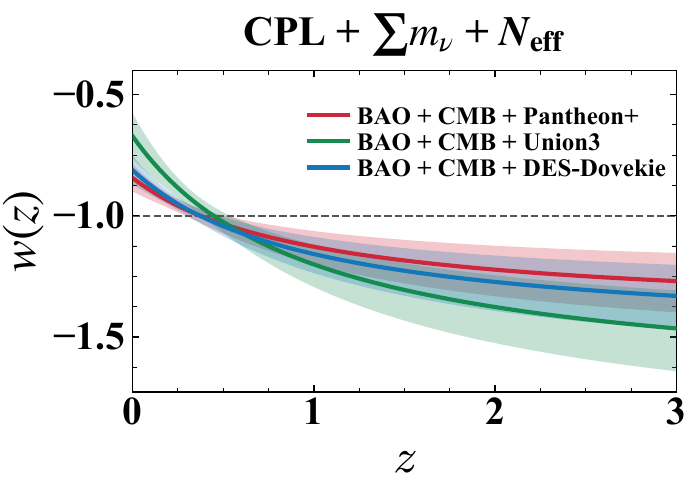}\hfill\eoscellcompact{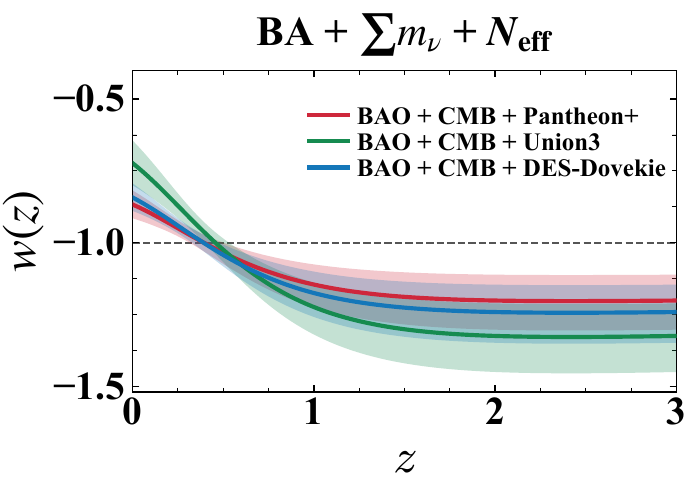}\hfill\eoscellcompact{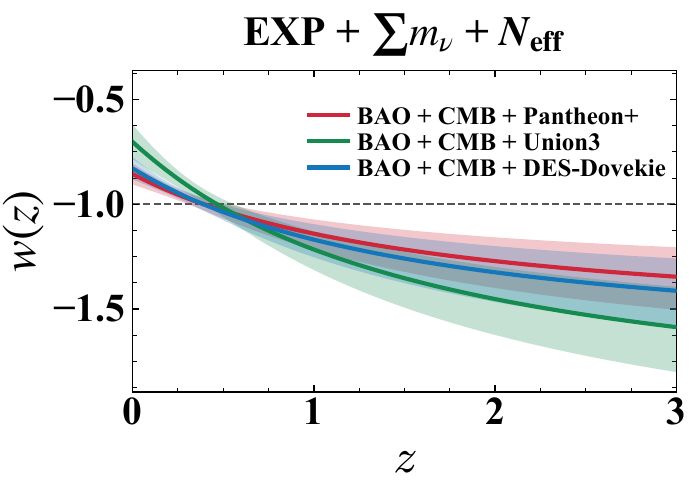}
\par\vspace{0pt}
\makebox[\textwidth][c]{\eoscellcompact{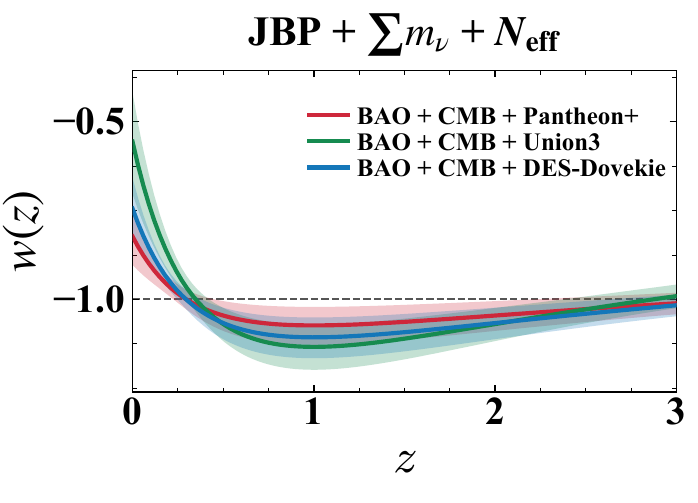}\hspace{0.012\textwidth}\eoscellcompact{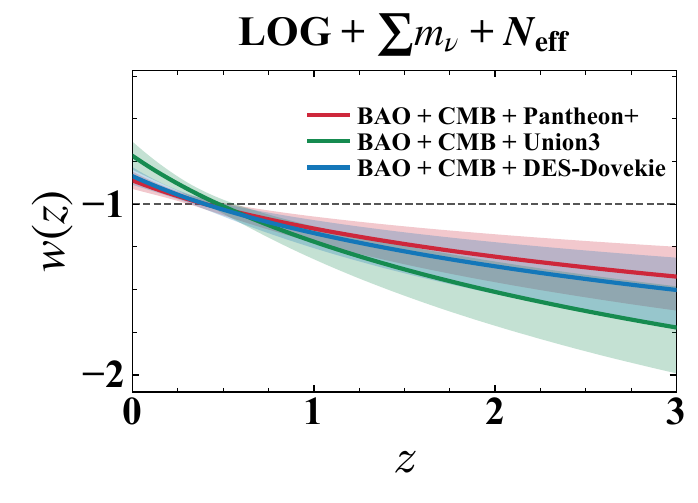}}
\caption{Reconstructed evolution of the dark energy equation of state $w(z)$ for the five dynamical models. The upper, middle, and lower groups show the baseline, $+\mathrm{CC}$, and free-$N_{\rm eff}$ analyses, respectively. Solid lines represent posterior medians, and shaded regions indicate central 68\% credible intervals. The horizontal dashed line denotes $w(z)=-1$.}
\label{fig:eos_evolution_all}
\end{figure*}

We also examine the evolution of the dark energy equation of state $w(z)$ in the five dynamical dark energy models. Figure~\ref{fig:eos_evolution_all} shows the reconstructed results for the baseline, $+\mathrm{CC}$, and free-$N_{\rm eff}$ analyses. In the baseline analysis, the median curves generally change from $w(z)>-1$ at low redshift to $w(z)<-1$ at high redshift, which is consistent with quintom dark energy models~\cite{Quintom1,Quintom2,Quintom3,Quintom4}. The shape depends on the parametrization models, and the data favor negative values of $w_a$. Among them, $w(z)$ decreases monotonically with redshift in CPL, EXP, and LOG, while in BA and JBP, it first decreases and then increases. In BA, $w(z)$ reaches a minimum at $z=1+\sqrt{2}\simeq2.41$, it then approaches $w_0+w_a$ at high redshift. In JBP, the minimum occurs at $z=1$, while at high redshift, $w(z)$ increases toward $w_0$. The different parameterizations therefore give different evolution histories.

\par

The reconstructed $w(z)$ also depends on the supernova sample. In CPL, BA, EXP, and LOG, Union3 generally gives more negative values at higher redshift than Pantheon+ and DES-Dovekie. This agrees with the differences in the constraints on $w_0$ and $w_a$. The 68\% credible intervals generally become wider with increasing redshift, which is more noticeable in CPL, EXP, and LOG. Adding CC data causes only small changes in the median curves. It also generally makes the credible intervals slightly narrower. Allowing $N_{\rm eff}$ to vary has little effect on the median curves. However, the credible intervals tend to become wider, especially at higher redshift. These changes are smaller in JBP. Overall, the two extended analyses have little effect on the general evolution of $w(z)$. They mainly change the uncertainties in the reconstructed results.
\par

\begingroup\looseness=-1

Beyond the differences between cosmological models and datasets, we also examine how improved BAO measurement precision affects the parameter constraints. For this purpose, we consider an idealized Y5 scenario in the $\Lambda$CDM model. We keep the DESI DR2 BAO central values and effective redshifts unchanged, while reducing the covariance matrix to 60\% of its original value. The other datasets and model settings remain unchanged. Compared with the baseline analysis, the 95\% upper limit on $\sum m_\nu$ decreases from $0.0683$ to $0.0618\,\mathrm{eV}$, an improvement of about 9.5\%. The constraint on the high-mass region also becomes tighter. In particular, the posterior probability of $\sum m_\nu\geq0.10\,\mathrm{eV}$ decreases from $0.006148$ to $0.004057$, a reduction of approximately 34.0\%. The corresponding one-sided Gaussian-equivalent significance increases from $2.504\,\sigma$ to $2.647\,\sigma$. This indicates a smaller posterior probability above the chosen mass threshold, rather than a direct exclusion of inverted ordering. Improved BAO precision also affects the constraints on other cosmological parameters, $\Omega_{\rm m}$ changes from $0.3021\pm0.0036$ to $0.3002\pm0.0030$, while $H_0$ changes from $68.27\pm0.29$ to $68.42\pm0.24\,\mathrm{km\,s^{-1}\,Mpc^{-1}}$. Their uncertainties decrease by approximately 16.7\% and 17.2\%, respectively. These results suggest that more precise BAO measurements can further tighten the constraints on the neutrino mass and other cosmological parameters under the assumptions of our idealized forecast.

\FloatBarrier
\section{Conclusions}
\label{sec:conclusions}

In this work, we combine DESI DR2 BAO and CMB data with three supernova samples (Pantheon+, Union3, and DES-Dovekie) to compare neutrino mass constraints in seven cosmological models. We find that adding more dark energy parameters does not always weaken the constraints. In $\Lambda$CDM, the 95\% upper limits on the total neutrino mass range from $0.0683$ to $0.0706\,\mathrm{eV}$, while $w$CDM gives slightly tighter limits of $0.0631\sim0.0661\,\mathrm{eV}$. However, when the dark energy equation of state is allowed to evolve with redshift, the upper limits generally become weaker. Among the five dynamical dark energy models, JBP gives the tightest constraints and LOG the weakest. The differences between supernova samples also become larger. We further calculate the posterior probability of $\sum m_\nu\geq0.10\,\mathrm{eV}$ and convert it into a one-sided Gaussian-equivalent significance. The values are $2.366\sim2.504\,\sigma$ for $\Lambda$CDM, $2.514\sim2.580\,\sigma$ for $w$CDM, and $0.783\sim1.906\,\sigma$ for the five dynamical dark energy models.

Besides these model differences, we also examine the effects of additional data and free parameters. Adding CC data lowers the neutrino mass upper limits in 20 of the 21 combinations, whereas allowing $N_{\rm eff}$ to vary increases them in 19 combinations. Meanwhile, the dynamical dark energy models also show different evolution of $w(z)$. Since measurement precision can also affect the results, we consider an idealized Y5 scenario with improved BAO precision. In $\Lambda$CDM, the neutrino mass upper limit decreases from $0.0683\,\mathrm{eV}$ in the baseline analysis to $0.0618\,\mathrm{eV}$, an improvement of about 9.5\%. The corresponding one-sided Gaussian-equivalent significance also increases from $2.504\,\sigma$ to $2.647\,\sigma$. Although this forecast is based on a simplified assumption about measurement precision, it suggests that more precise BAO measurements may further tighten the neutrino mass constraints. With more observational data and improved precision in the future, we may also gain a better understanding of how different dark energy models affect these constraints.

\section{ACKNOWLEDGMENTS}
This work is supported by the Natural Science Foundation of Henan under Contract No. 242300421163, the National Natural Science Foundation of China (NSFC) under Contract No. 12375071, and the Double First-Class Initiative Construction Project of Henan University (No: HENU202602030).

\end{document}